\documentclass[pdflatex,iicol,sn-mathphys-num]{sn-jnl}
\usepackage{subcaption}
\usepackage{amsmath,amssymb,amsfonts}
\usepackage{float}
\usepackage{placeins}
\usepackage{textcomp,nicefrac}
\usepackage{xurl}
\usepackage[switch,mathlines]{lineno}

\begin{document}
\title{Full simulation and reconstruction of the endcap DIRC-like time-of-flight detector for the Super Tau-Charm Facility}

\author[1]{\fnm{Zhenzhuo} \sur{Liang}}
\equalcont{These authors contributed equally to this work.}
\author[2]{\fnm{Yutong} \sur{Feng}}
\equalcont{These authors contributed equally to this work.}
\author[1]{\fnm{Wenhui} \sur{Tian}}
\author*[2]{\fnm{Binbin} \sur{Qi}}\email{qbb180@ustc.edu.cn}
\author[2]{\fnm{Xuesen} \sur{Lin}}
\author[2]{\fnm{Hao} \sur{Pang}}
\author[1]{\fnm{Cong} \sur{Geng}}
\author[2]{\fnm{Ming} \sur{Shao}}
\author[2]{\fnm{Jianbei} \sur{Liu}}

\affil[1]{\orgdiv{School of Physics}, \orgname{Sun Yat-sen University}, \orgaddress{\city{Guangzhou}, \postcode{510275}, \country{China}}}
\affil[2]{\orgdiv{Department of Modern Physics}, \orgname{University of Science and Technology of China}, \orgaddress{\city{Hefei}, \postcode{230026}, \country{China}}}

\abstract{

A DIRC-like time-of-flight (DTOF) detector is proposed for endcap particle identification (PID) at the Super Tau-Charm Facility (STCF). This work presents the full simulation and reconstruction of the DTOF within the STCF offline software framework, incorporating optical-photon transport, photomultiplier and readout-electronics digitization, and full-detector background mixing. The reconstruction combines digitized photon hits with reconstructed track states extrapolated to the radiator. Both timing- and imaging-based PID algorithms employ a revised extended-likelihood formulation that incorporates the expected signal yield without explicit signal–background convolution. A hybrid strategy switching between the two algorithms is developed to improve computational efficiency while maintaining a pion identification efficiency above 97\% at a kaon misidentification rate of 2\% across much of the detector acceptance at 2 GeV/$c$. For both simulated physics samples, the hybrid strategy reduces the mean DTOF reconstruction CPU time by at least 50\% relative to the imaging-based configuration. The predicted single-track PID performance is qualitatively consistent with prototype beam-test results at a comparable kinematic working point. To handle overlapping photon signals in multi-track events, two reconstruction strategies, termed Batch and Split modes, are developed, with comparable PID performance maintained for tracks with an opening angle greater than 5\textdegree{}. The full simulation and reconstruction chain is further evaluated using realistic simulated physics events with background mixing, providing a basis for endcap PID in future STCF physics analyses.
}
\keywords{Super Tau-Charm Facility, Cherenkov detector, Full detector simulation, Detector digitization, Particle identification, Multi-track reconstruction}

\maketitle

\bmhead{Acknowledgements}
We thank the Hefei Comprehensive National Science Center for their strong support
on the STCF key technology research project.

\section{Introduction}
The Super Tau-Charm Facility (STCF)~\cite{achasov2024stcf,bao2025conceptualdesignreportsuper}
is a future high-luminosity electron-positron collider in China. It is designed to operate at center-of-mass
energies from 2 to 7\,GeV with a peak luminosity above $0.5 \times 10^{35}~\text{cm}^{-2}\text{s}^{-1}$.
This energy range covers the transition between non-perturbative and perturbative quantum chromodynamics (QCD).
The STCF physics program includes studies of $\tau$ leptons~\cite{pich2024tauphysicsopportunitiessuper}
and charm hadrons, $CP$ violation~\cite{cheng2025cpviolationstudiessuper},
hadron structure and non-perturbative strong interactions, and searches for exotic hadrons
and physics beyond the Standard Model. The STCF detector consists of an inner
tracker~\cite{zhou2023design,zhang2025simulationmapsmapsbasedinner}, a main drift chamber
(MDC)~\cite{jia2025noisefilteringalgorithmbased}, a particle identification (PID) system, an electromagnetic
calorimeter (EMC)~\cite{jia2023lightyieldenhancementmethod}, a superconducting solenoid, and a muon detector.
Under the high-rate conditions expected at STCF, the PID system shall provide a pion identification efficiency
of at least 97\% at $p\leq 2$\,GeV/$c$ and a kaon misidentification rate of 2\% within the detector acceptance.

Cherenkov detection is an established technique for charged-hadron identification in high-energy physics
experiments~\cite{vavra2000particle,dimauro2005hmpid}. To meet this requirement in the endcap of the STCF, 
a detection of internally reflected Cherenkov light (DIRC)-like
time-of-flight (DTOF) detector has been proposed~\cite{qi2021dirc}. In a DIRC detector, fused silica works as
both the Cherenkov radiator and the light guide. Cherenkov photons propagate through the radiator by total
internal reflection, preserving information about their emission directions. In the DTOF design, an array of
microchannel plate photomultiplier tubes (MCP-PMTs) is coupled to the outer side of the radiator to measure
the positions and arrival times of the detected photons~\cite{qi2021dirc}.

Previous standalone simulations established the DTOF concept and developed the time-of-flight (TOF)-based and imaging-based
likelihood reconstruction methods~\cite{qi2021dirc,qi2023imaging}. Experimental studies subsequently tested
some prototypes with both cosmic rays and hadron beams, demonstrating the strong potential of the DTOF detector
for PID purposes~\cite{li2023dtofcosmic,qi2025dtoffullsize,lin2026dtofbeam}.
Full-detector simulation frameworks, such as that developed for ATLAS, integrate the geometry and simulated response of multiple subdetectors within a common software environment~\cite{atlas2010sim}.
To extend the previous DTOF studies to the full STCF detector environment, this work implements DTOF simulation, digitization, and reconstruction within the Offline Software of Super Tau-Charm Facility (OSCAR) framework.
The TOF-based and imaging-based algorithms use a revised extended likelihood that incorporates the expected signal yield.
A hybrid strategy switches between the two algorithms to reduce processing time while retaining particle identification performance.
For tracks hitting the same sector, two processing modes, Batch and Split, are developed to handle overlapping photon signals.
The reconstruction algorithms and multi-track processing modes are evaluated using single-track and multi-track samples, respectively.
The full workflow is evaluated using physics events.

\section{Simulation and Digitization}
\label{sec:sim_digi}

\subsection{Simulation}
\begin{figure}[t]
    \centering
    \includegraphics[width=\linewidth]{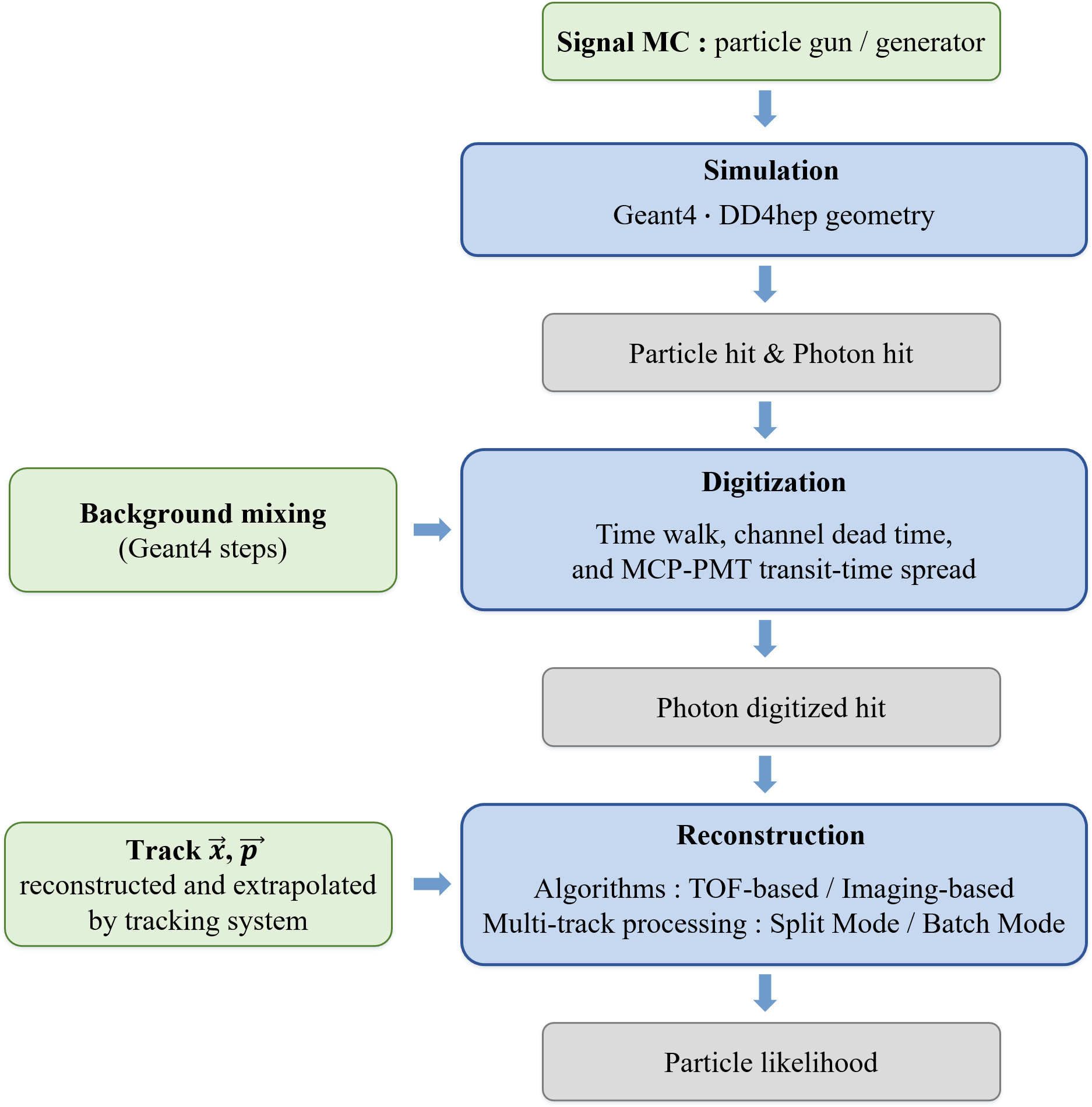}
    \caption{DTOF simulation, digitization, and reconstruction workflow in OSCAR}
    \label{fig:dtof_workflow}
\end{figure}

The DTOF software is developed within OSCAR, which provides a common framework for detector simulation, digitization, reconstruction, calibration, and physics analysis at STCF~\cite{Ai:2024yqx,huang2023designdevelopmentcoresoftware}.
DD4hep~\cite{liDD4hep} provides a unified description of the detector geometry and materials, while the PODIO-based event data model facilitates the storage and exchange of event data, including simulated hit collections~\cite{shi2025parallelized}.
The complete DTOF simulation, digitization, and reconstruction chain is implemented within this framework, as illustrated in \figurename~\ref{fig:dtof_workflow}.
The DTOF is simulated as part of the full STCF detector model using Geant4~\cite{collaboration2003geant4}, which relies on the geometry and material description provided by DD4hep to simulate particle interactions and optical-photon transport.

\begin{figure*}[htbp]
\centering
\begin{subfigure}[t]{0.32\textwidth}
\centering
\vspace{0pt}
\parbox[c][4.5cm][c]{\linewidth}{\centering
\includegraphics[width=\linewidth,height=4.5cm,keepaspectratio]{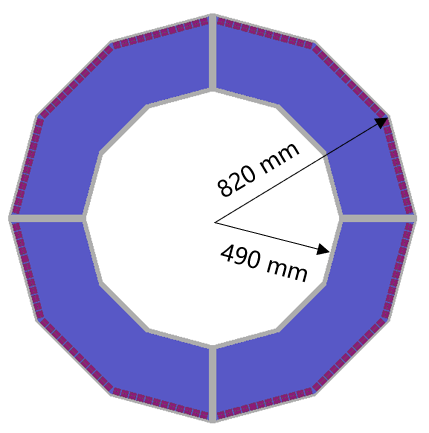}}
\caption{DTOF disc}
\label{fig:DTOF_disc}
\end{subfigure}
\hfill
\begin{subfigure}[t]{0.32\textwidth}
\centering
\vspace{0pt}
\parbox[c][4.5cm][c]{\linewidth}{\centering
\includegraphics[width=\linewidth,height=4.2cm,keepaspectratio]{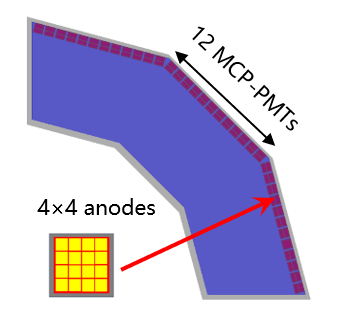}}
\caption{DTOF sector}
\label{fig:DTOF_sector}
\end{subfigure}
\hfill
\begin{subfigure}[t]{0.32\textwidth}
\centering
\vspace{0pt}
\parbox[c][4.5cm][c]{\linewidth}{\centering
\includegraphics[width=\linewidth,height=4.2cm,keepaspectratio]{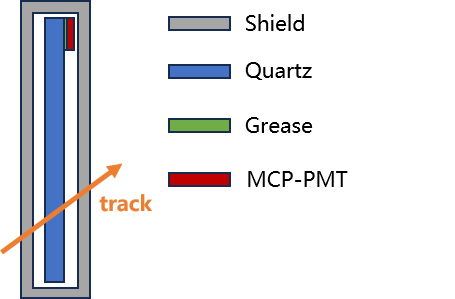}}
\caption{DTOF sector side view}
\label{fig:DTOF_sector_side_view}
\end{subfigure}
\caption{DTOF geometry}
\label{fig:DTOF_overview}
\end{figure*}

As part of the full-detector layout optimization, the DTOF endcaps are moved closer to the interaction point to avoid geometrical overlap with the barrel PID detector.
As shown in \figurename~\ref{fig:DTOF_overview}, two discs are placed at
$z=\pm 1440$~mm with inner and outer radii of 490~mm and 820~mm, respectively. 
The nominal DTOF acceptance covers the polar-angle ranges $20^\circ<\theta<28^\circ$ and $152^\circ<\theta<160^\circ$. 
Each sector contains a 15-mm-thick fused-silica plate coupled with 36 multi-anode MCP-PMTs
which are divided into three arrays.  Each MCP-PMT has a $4\times4$ anode array with a pixel size of 5.5~mm $\times$ 5.5~mm. 

The optical-photon simulation incorporates wave\-length-dependent optical parameters of the DTOF,
including the refractive index of fused silica, its bulk attenuation, losses from repeated total internal
reflections, the transmission of the optical grease, and the photon detection efficiency of the MCP-PMT.
To accelerate the optical simulation, the photon-detection probability is sampled when each photon is 
created in the radiator. A photon is retained with probability

\begin{equation}
P_{\mathrm{keep}}(\lambda)=\mathrm{QE}(\lambda)
T_{\mathrm{grease}}(\lambda),
\label{eq:fast_qe_sampling}
\end{equation}

where \(\mathrm{QE}(\lambda)\) is the measured quantum efficiency and \(T_{\mathrm{grease}}(\lambda)\)
is the grease transmittance. Rejected photons are terminated
immediately, while accepted photons undergo the full optical transport. The efficiency at the photocathode boundary 
is set to unity so that the QE is applied only once.

The simulation produces two types of hit collections. The charged-particle hit collection stores the particle identity,
kinematics, and other relevant quantities when the particle enters the fused-silica radiator. 
The photon-hit collection stores the parent-track association, anode channel, global
arrival time at the photocathode, optical path length, and other information used for diagnostic purposes or for
studying the detector response.

\begin{figure*}[htbp]
\centering
\begin{subfigure}[t]{0.48\textwidth}
\centering
\includegraphics[width=\linewidth,height=6cm,keepaspectratio]{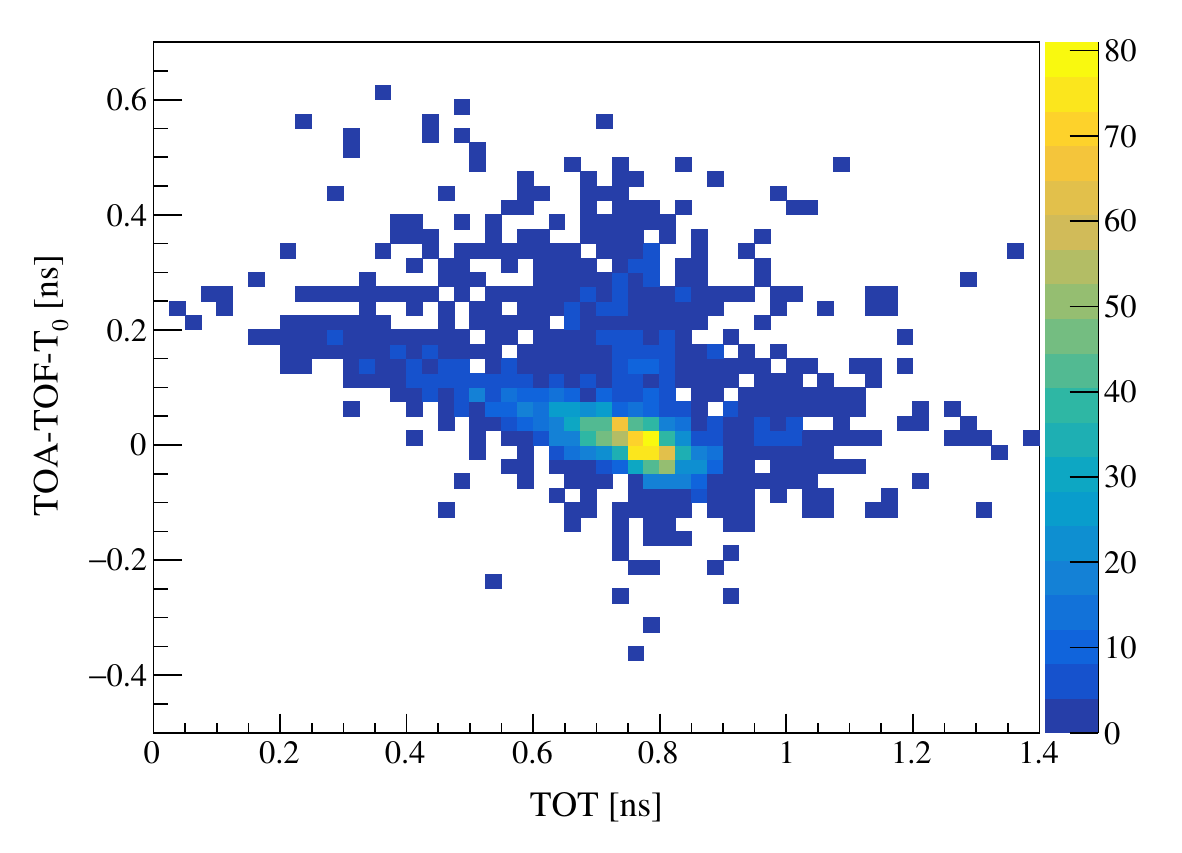}
\caption{Before correction}
\end{subfigure}%
\begin{subfigure}[t]{0.48\textwidth}
\centering
\includegraphics[width=\linewidth,height=6cm,keepaspectratio]{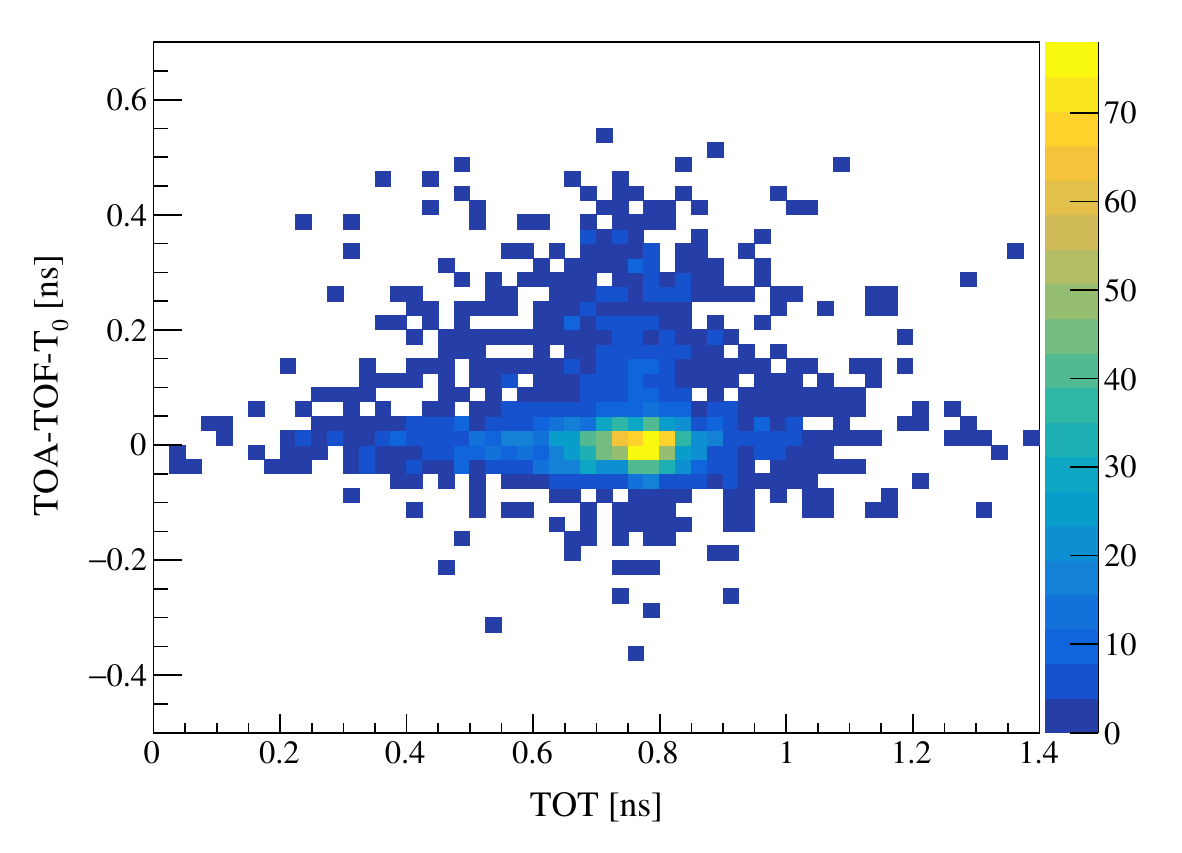}
\caption{After correction}
\end{subfigure}
\caption{Distributions of $\mathrm{TOA}-\mathrm{TOF}-T_0$ versus TOT
(a) before and (b) after time-walk correction}
\label{fig:TOA_TOT_correction}
\end{figure*}

\subsection{Digitization}
The photon hits from the simulation provide the anode channel and ideal time of arrival (TOA) of each
photon detected at the MCP-PMT photocathode. This TOA includes the charged-particle TOF 
from the collision point to the DTOF and the subsequent optical-photon propagation time in the radiator, 
but not the MCP-PMT transit-time fluctuation or the readout electronics response.
Digitization converts these Monte Carlo (MC) truth hits into signals representative of the experimental readout.
The MCP-PMT transit time spread (TTS) and the time-walk effect associated with constant-threshold
discrimination are modeled using laser-test data for the Hamamatsu R10754-07-M16 MCP-PMT~\cite{hamamatsuR10754}.
The dead time of each electronic channel is also included. The prototype readout electronics achieved a
single-channel timing accuracy better than 10\,ps~\cite{qi2025dtoffullsize}; therefore, no additional electronics
timing smearing is applied in this digitization. Background mixing is also included to account
for additional photon hits and their effect on signal detection.

\subsubsection{MCP-PMT TTS}
The TTS introduces a fluctuation in the measured photon arrival time.
Precise characterization of the MCP-PMT timing response is essential for 
the time measurement of Cherenkov light~\cite{wu2023pmtwaveform}.

The measured TTS spectrum is parameterized by a double-Gaussian function. Using
$(A_i,\mu_i,\sigma_i)$ to denote the fractional component area, mean, and width, respectively, the two
components are $(0.67,0,28)$ and $(0.33,135,135)$, with the means and widths given in ps.
For each detected photon, the TTS-induced time offset $\Delta t_{\mathrm{TTS}}$ is sampled from this
double-Gaussian distribution.

\subsubsection{Time-Walk Simulation}

Constant-threshold discrimination of photoelectron signals introduces a time-walk shift in the measured
TOA. The dependence of this shift on the time-over-threshold (TOT) is modeled using a
linear parameterization of the measured TOA--TOT correlation~\cite{qi2025dtoffullsize}. 
To generate the TOT values required by this model,
the measured TOT spectrum is parameterized by a
triple-Gaussian function with components $(A_i,\mu_i,\sigma_i)=(0.52,780,40)$, $(0.33,730,80)$, and
$(0.15,700,220)$, with the means and widths given in ps.
The TOT of each detected photon is sampled from this distribution independently of its TTS contribution.
The corresponding time-walk offset is calculated as

\begin{equation}
\Delta t_{\mathrm{TW}}=(\mathrm{TOT}_{\mathrm{true}}-\mathrm{TOT}_{\mathrm{mean}})\times\mathrm{CALIPAR},
\label{eq:time_walk_shift}
\end{equation}

where $\mathrm{TOT}_{\mathrm{mean}}=780\,\mathrm{ps}$ and $\mathrm{CALIPAR}=-0.35$~\cite{qi2025dtoffullsize},
and $\mathrm{TOT}_{\mathrm{true}}$ denotes the sampled TOT.

After the TTS and time-walk offsets are obtained, they are superimposed on the Geant4 photon arrival time
$t_{\mathrm{Geant4}}$, defined as the global time at which the photon is detected by MCP-PMTs and already
including the 40\,ps event-start-time ($T_0$) uncertainty simulated in OSCAR, to produce the digitized TOA:

\begin{equation}
\mathrm{TOA}=t_{\mathrm{Geant4}}+\Delta t_{\mathrm{TTS}}+\Delta t_{\mathrm{TW}}.
\label{eq:raw_TOA}
\end{equation}

To illustrate the time-walk effect,
\figurename~\ref{fig:TOA_TOT_correction} shows
$\mathrm{TOA}-\mathrm{TOF}-T_0$ versus TOT.
The TOT dependence observed in panel (a) is removed by the time-walk
correction in panel (b). This correction is applied before reconstruction.

\subsubsection{Channel Dead Time}
After the timing quantities are sampled, the digitized hits are grouped by readout channel and ordered by TOA.
A 5~ns non-paralyzable dead time is applied independently to each channel~\cite{wu2021tottdc}: the earliest hit is retained,
while subsequent hits within 5~ns of the most recently retained hit are discarded. Discarded hits do not
extend the dead-time interval.

\subsubsection{Background Mixing}
The models described above account for the MCP-PMT timing response and readout electronics effects.
In experimental conditions, however, signal events are also accompanied by background photon hits,
which can produce additional readout signals or prevent signal hits from being recorded during the
channel dead time. Beam-induced and physics backgrounds are therefore simulated and mixed with
the signal at the photon-hit level before digitization.

The beam-background samples include luminosity-related processes, primarily radiative Bhabha
scattering and two-photon interactions, together with Touschek and beam--gas backgrounds~\cite{fang2024background}, while the physics
background accounts for pileup from additional $e^+e^-$ interactions~\cite{achasov2024stcf,zhou2024globaltrackfindingbased}.
The mixed samples give an average background rate of approximately $10^{5}$\,Hz per DTOF readout channel.

Signal and background photon hits undergo the same TTS, TOT, and time-walk simulation. The channel dead-time
selection is then applied to the combined hit sequence, so that the mixing accounts for both accidental
photon hits and signal losses caused by channel occupancy. Each surviving digitized hit records the channel ID,
TOA, and TOT for subsequent processing, as described in Section~\ref{sec:reconstruction}.

\subsection{Photoelectron Yield}
\begin{figure*}[htbp]
\centering
\includegraphics[height=7cm, keepaspectratio]{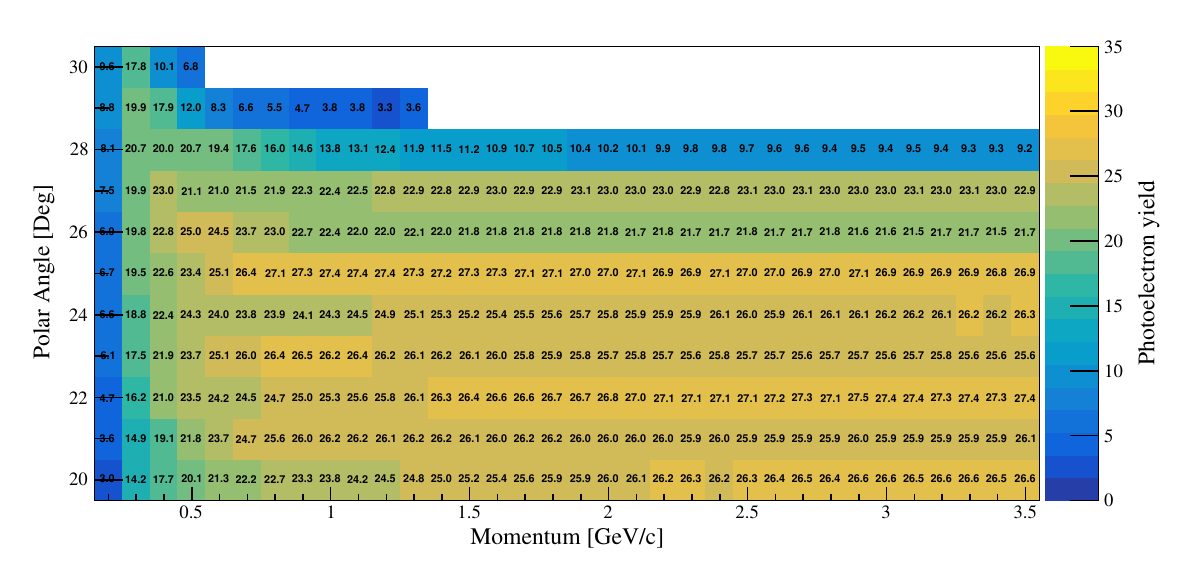}
\caption{Photoelectron yield for pions at different generated momenta $p$
and generated polar angles $\theta$, without background mixing}
\label{fig:Npe}
\end{figure*}

Single-track samples without background mixing are used to evaluate the photoelectron yield
at different momenta and polar angles ($\theta$). The yields for pions and kaons are similar at high
momentum; the pion results are shown in \figurename~\ref{fig:Npe}.

The typical detected yield is approximately 27 photoelectrons per track.
For comparison, cosmic-ray tests of the full-size DTOF prototype reported
a mean yield of 20.6 photoelectrons per track in the central region after
photon-hit selection~\cite{qi2025dtoffullsize}.

Within the full STCF detector model, the detected yield varies across the DTOF acceptance and decreases significantly near the detector edge. For tracks incident near the MCP-PMT array, the shorter optical propagation paths
concentrate the photon hits in fewer readout channels, increasing the number of hits discarded by the
channel dead time. Tests with a much shorter channel dead time show an increased digitized hit count,
confirming the contribution of dead-time losses to the reduced photoelectron yield in this region.

The non-monotonic angular dependence in \figurename~\ref{fig:Npe} is mainly a geometrical effect of the
radiator and photon-sensor layout. When the incident polar angle changes, the internally
reflected photon pattern is effectively shifted up or down inside the radiator. As a result, photons that
would otherwise reach an MCP-PMT channel can be intercepted by the absorbing top surface, while photons that
would otherwise be absorbed can be shifted onto the MCP-PMT array. The competition between these two effects
leads to the quasi-periodic variation of the detected photoelectron yield with $\theta$. The magnetic field also
affects the effective angular acceptance. Charged particles are bent before reaching the endcap region, and the
bending is more pronounced at low momentum. Therefore, some tracks generated at relatively large polar angles can
be deflected into the DTOF sensitive area, modifying the acceptance relative to the straight-line geometrical
expectation.

\section{Reconstruction Methods}
\label{sec:reconstruction}
DTOF reconstruction relies on charged-track information from the STCF tracking system, including the inner tracker
and the MDC~\cite{guo2026mdc}. Track finding, fitting, and extrapolation~\cite{ai2023implementationactsstcftrack,zhou2024globaltrackfindingbased}
provide the track state at the DTOF radiator.
Based on this track input, the TOF-based and imaging-based algorithms are used for particle identification.

Digitization provides the channel ID, TOA, and TOT for each hit. Before reconstruction, the TOA is
corrected for the time-walk effect using the corresponding TOT. Only the channel ID and corrected TOA are then
supplied to the reconstruction algorithms. Hereafter, TOA refers to the corrected value used in reconstruction.

Both algorithms incorporate the expected signal yield directly into an extended likelihood:

\begin{equation}
    \mathcal{L}_{h}
    =e^{-\bar{N}_h}
      \prod_{i=1}^{N_{\mathrm{p.e.}}} [\bar{N}_h S_h(x_i)+B].
    \label{eq:common_extended_likelihood}
\end{equation}

Here, $\bar{N}_h$ is the expected number of signal photoelectrons under particle hypothesis $h$,
$N_{\mathrm{p.e.}}$ is the observed number of photoelectrons, $S_h(x_i)$ is the normalized signal 
probability density function (PDF) for the single-photon observable $x_i$, and $B$ is the constant background intensity.
The observable $x_i$ depends on the algorithm, as described below. Unlike the formulation used in the previous
studies~\cite{qi2021dirc,qi2023imaging}, this expression includes the photon-yield information without
a separate convolution of signal and background multiplicity distributions. The factor $e^{-\bar N_h}$ is the
Poisson normalization factor.
Constants common to all hypotheses, such as $N_{\mathrm{p.e.}}!$, are omitted because they cancel in log-likelihood differences.

\subsection{TOF-Based Algorithm}
\begin{figure}[htbp]
\centering
\includegraphics[width=\linewidth]{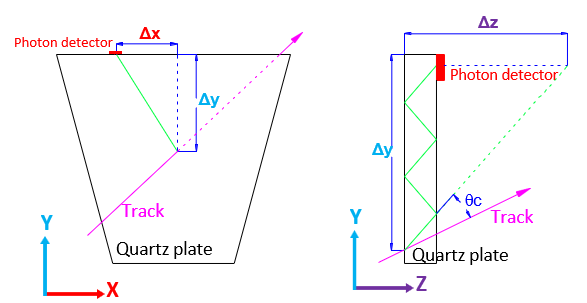}
\caption{Photon-path reconstruction used by the TOF-based algorithm}
\label{fig:tof_based_reconstruction}
\end{figure}

As illustrated in \figurename~\ref{fig:tof_based_reconstruction}, the TOF-based algorithm reconstructs the
particle TOF using the extrapolated track momentum and impact position, together with the channel ID and TOA
of each detected photon~\cite{qi2021dirc}. For each particle hypothesis, the Cherenkov angle is determined from
the track momentum and the assumed particle mass. The track impact position and the photon hit position
inferred from the MCP-PMT channel are then used to reconstruct possible photon propagation paths. For each
path, the photon time of propagation (TOP) is calculated and subtracted from the measured TOA to obtain a
candidate particle TOF. Among these candidates, the one closest to the expected TOF under the corresponding
particle hypothesis is selected for each photon.

In Eq.~\ref{eq:common_extended_likelihood}, $x_i=\Delta t_i^h$ represents the residual between the selected
candidate TOF and the expected TOF under hypothesis $h$. The expected signal yield, $\bar{N}_h$, is calculated
using the same analytical optical-response model as in the imaging-based algorithm, but with a coarser spatial
and wavelength discretization to reduce computational cost. Further details of the optical-path reconstruction
are provided in Ref.~\cite{qi2021dirc}.

\subsection{Imaging-Based Algorithm}
\begin{figure}[htbp]
\centering
\includegraphics[width=\linewidth]{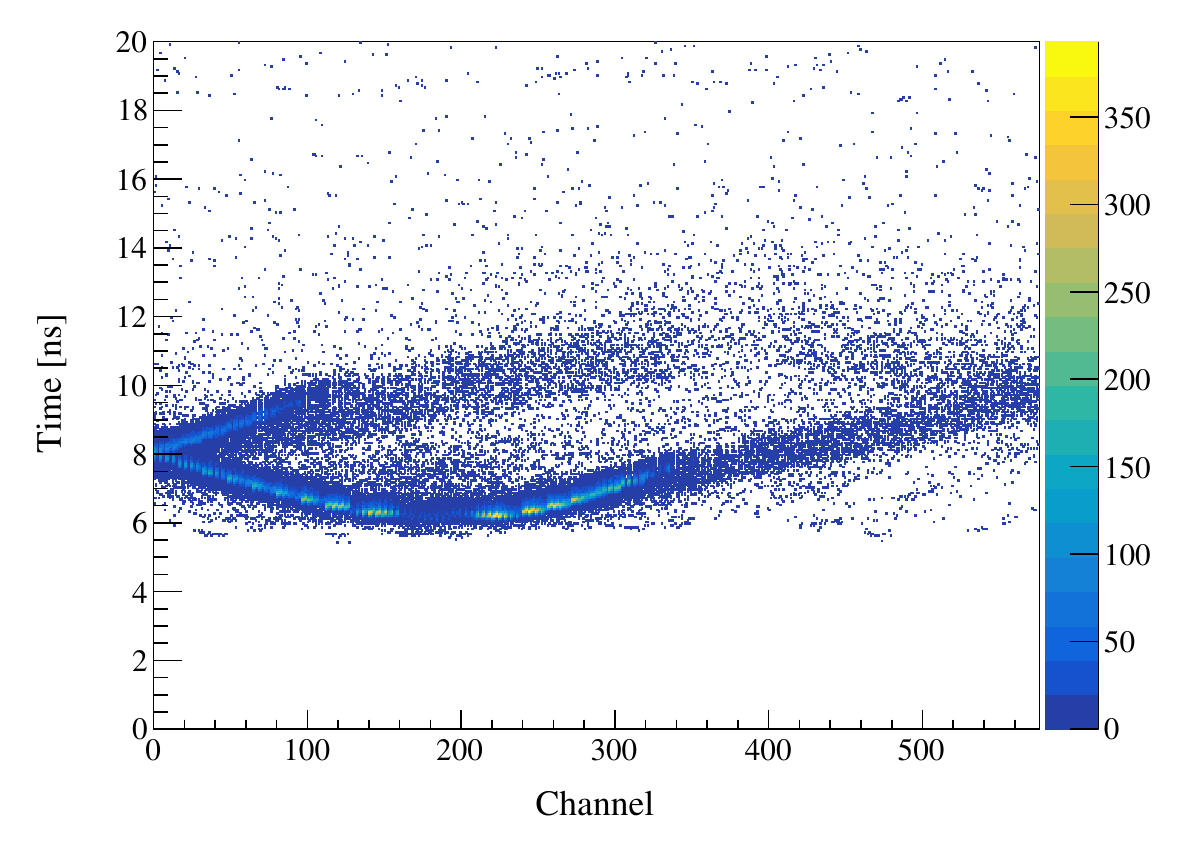}
\caption{Expected channel--TOA photon hit map used by the imaging-based algorithm}
\label{fig:imaging_based_reconstruction}
\end{figure}

As illustrated in \figurename~\ref{fig:imaging_based_reconstruction}, the imaging-based algorithm evaluates each
particle hypothesis by comparing the observed channel--TOA photon hit map with the corresponding expected
distribution~\cite{qi2023imaging}. The expected photon hit map is constructed using the same analytical
optical-response model, but with a finer discretization of the photon wavelength and the active area of each
MCP-PMT pixel. For each discretized element, the expected TOA and photoelectron yield are calculated. The
expected TOA is given by the sum of the particle TOF and the photon TOP. For each particle hypothesis, the TOF
is determined from track reconstruction, while the TOP is calculated from the optical path between the
Cherenkov emission point and the pixel center, accounting for possible internal reflections.

The contributions from all discretized elements are combined to form the expected channel--TOA photon hit map.
The integral of this map gives the expected signal yield, $\bar{N}_h$, while its normalized distribution defines
$S_h(ch,t)$. In Eq.~\ref{eq:common_extended_likelihood}, $x_i=(ch_i,t_i)$ denotes the MCP-PMT channel and TOA of
the $i$-th detected photon. The corresponding signal contribution is evaluated by interpolating the expected
photon hit map at $(ch_i,t_i)$. Further details of the analytical optical-response calculation are provided in
Ref.~\cite{qi2023imaging}.

Although the two algorithms use different single-photon observables, both evaluate the likelihood under each
particle hypothesis. Pion--kaon discrimination is based on the resulting log-likelihood difference

\begin{equation}
    \Delta\log\mathcal{L}_{\pi K}
    =\log\mathcal{L}_{\pi}-\log\mathcal{L}_{K}.
    \label{eq:delta_log_likelihood}
\end{equation}

\begin{figure*}[htbp]
\centering
\includegraphics[width=\textwidth]{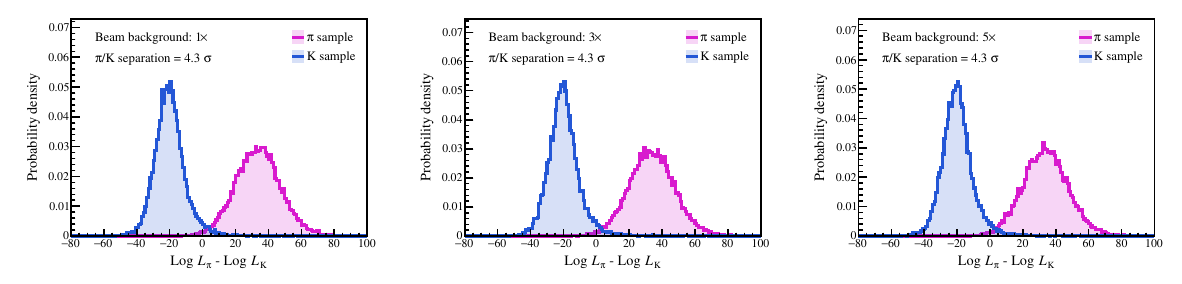}
\caption{Distributions of $\Delta\log\mathcal{L}_{\pi K}$ obtained with the imaging-based algorithm for
single-track pion and kaon samples at generated momentum $p=2$\,GeV/$c$ and generated polar angle
$\theta=24^\circ$, with the generated azimuthal angle $\phi$ spanning $0^\circ$--$360^\circ$.
The panels show $1\times$, $3\times$, and $5\times$ the nominal beam background from left to right.
The histograms are normalized to probability densities}
\label{fig:beam_background_dependence}
\end{figure*}

Positive values favor the pion hypothesis, whereas negative values favor the kaon hypothesis.
\figurename~\ref{fig:beam_background_dependence} shows distributions obtained with the imaging-based
algorithm for pion and kaon samples at $p=2.0$\,GeV/$c$ and $\theta=24^\circ$, with $\phi$ spanning
$0$--$360^\circ$. Applying a threshold to this variable provides $\pi/K$ identification, with the overlap
between the distributions determining the trade-off between pion efficiency and kaon misidentification. The
same likelihood-difference definition is used for the likelihood values obtained with the TOF-based algorithm.
To assess the impact of uncertainties in the beam-background simulation, the PID performance is also evaluated
with $3\times$ and $5\times$ the nominal beam background. The performance differs only slightly across the
three background levels shown in \figurename~\ref{fig:beam_background_dependence}.

\subsection{Multi-Track Processing Strategies}
When multiple tracks hit the same DTOF sector at the same time, their photons cannot be assigned unambiguously to
individual tracks. In the LHCb ring-imaging Cherenkov (RICH) detector, particle identification in events with overlapping Cherenkov rings uses an event-level likelihood based on photon hits and associated tracks~\cite{lhcb2013rich}.
For DTOF events with multiple tracks hitting the same sector, two processing modes are developed.
Tracks in the same sector are processed either jointly in Batch mode or independently in Split mode.
In either mode, the likelihood is evaluated using either the TOF-based or imaging-based algorithm.

\subsubsection{Batch Mode}
Batch mode constructs the photon hit maps of joint hypotheses for all tracks in a sector. For $n$ tracks, each assigned one of five
particle hypotheses, all $5^n$ combinations are evaluated using the photon hits in the sector.

With the TOF-based algorithm, each photon is evaluated against every track under the particle hypothesis assigned
to that track. For each photon--track pair, the timing residual is the difference between the candidate particle
TOF reconstructed from the photon and the expected TOF of that track under its assigned hypothesis, corresponding
to $\Delta t_i^h$ defined above. Each photon is associated with the track that gives the smallest absolute timing
residual, and its contribution is included in the likelihood term for that track.
With the imaging-based algorithm, the expected photon hit maps of all tracks under their assigned hypotheses
are summed, and each photon is evaluated against the combined photon hit map. Batch mode therefore accounts explicitly
for the competing photon sources in the joint hypothesis.

\subsubsection{Split Mode}
Split mode reconstructs each track independently under the five particle hypotheses, treating it as the only
signal-photon source in the sector. All hits in the sector enter each per-track likelihood, while hits
inconsistent with the assumed response contribute mainly through the background term.
Split mode avoids the joint-hypothesis space and directly provides per-track likelihood values.

\section{Evaluation of Reconstruction Methods}
\label{sec:performance}

Single-track samples are used to compare the TOF-based and imaging-based algorithms and establish
a hybrid reconstruction strategy. Controlled samples containing two tracks are then used to compare Batch and Split modes.
The reconstruction is further evaluated with simulated physics samples in Section~\ref{subsec:physics_performance}.

Throughout this section and Section~\ref{subsec:physics_performance}, efficiencies are evaluated relative to the samples remaining after the stated event-
and track-selection requirements. For selected tracks, the pion identification efficiency and kaon
misidentification rate are defined as

\begin{equation}
    \epsilon_{\pi}=\frac{N(\pi\rightarrow\pi)}{N_{\pi}},\qquad
    \epsilon_{K\rightarrow\pi}=\frac{N(K\rightarrow\pi)}{N_{K}},
    \label{eq:pid_metrics}
\end{equation}

where $N_{\pi}$ and $N_K$ are the numbers of selected pion and kaon tracks, respectively. A track is identified
as a pion when $\Delta\log\mathcal{L}_{\pi K}$ exceeds the working-point threshold specified for each study.

\subsection{Single-Track Algorithm Comparison}
\label{subsec:single_track_pid}
Dedicated single-track MC samples of pions and kaons at different momenta and polar angles
are used to evaluate the baseline PID performance.
The generated azimuthal angle $\phi$ spans $0^\circ$--$360^\circ$.
During digitization, the DTOF background is mixed with the pion and kaon samples, 
whereas no background is applied to the other detectors.
Events are retained only if the primary particle does not decay,
hits the DTOF radiator, and is associated with exactly one reconstructed charged track that can be
extrapolated to the DTOF radiator. In each bin of momentum $p$ and polar angle $\theta$, the
$\Delta\log\mathcal{L}_{\pi K}$ threshold is adjusted using the pion and kaon distributions to fix the kaon
misidentification rate at 2\%.
\begin{figure}[htbp]
    \centering
    \includegraphics[width=\linewidth]{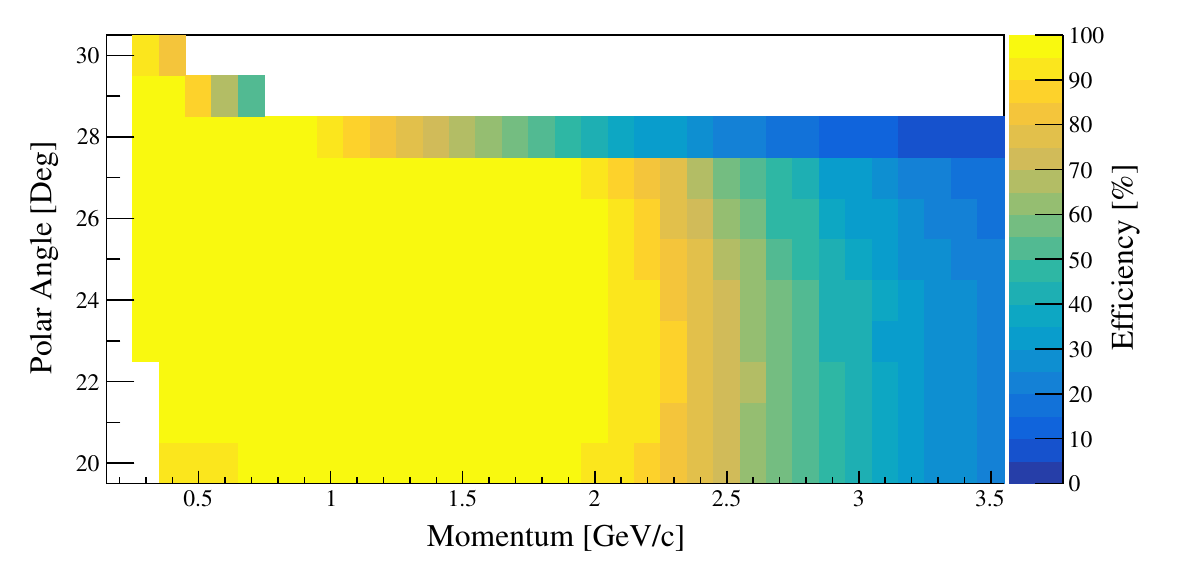}\\(a)

    \vspace{0.5em}
    \includegraphics[width=\linewidth]{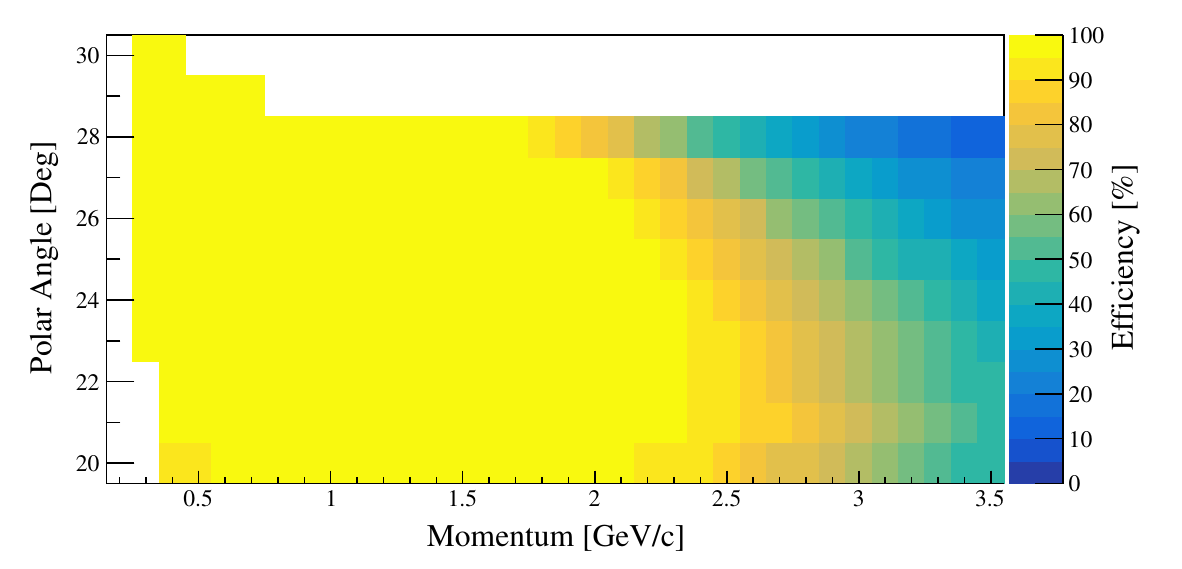}\\(b)

    \caption{Pion identification efficiencies at different generated momenta $p$
    and generated polar angles $\theta$, obtained with (a) the TOF-based and
    (b) the imaging-based algorithm at a fixed kaon misidentification rate of 2\%}
    \label{fig:timging_imaging_comparison}
\end{figure}

\begin{figure*}[htbp]
	\centering
	\includegraphics[height=7cm, keepaspectratio]{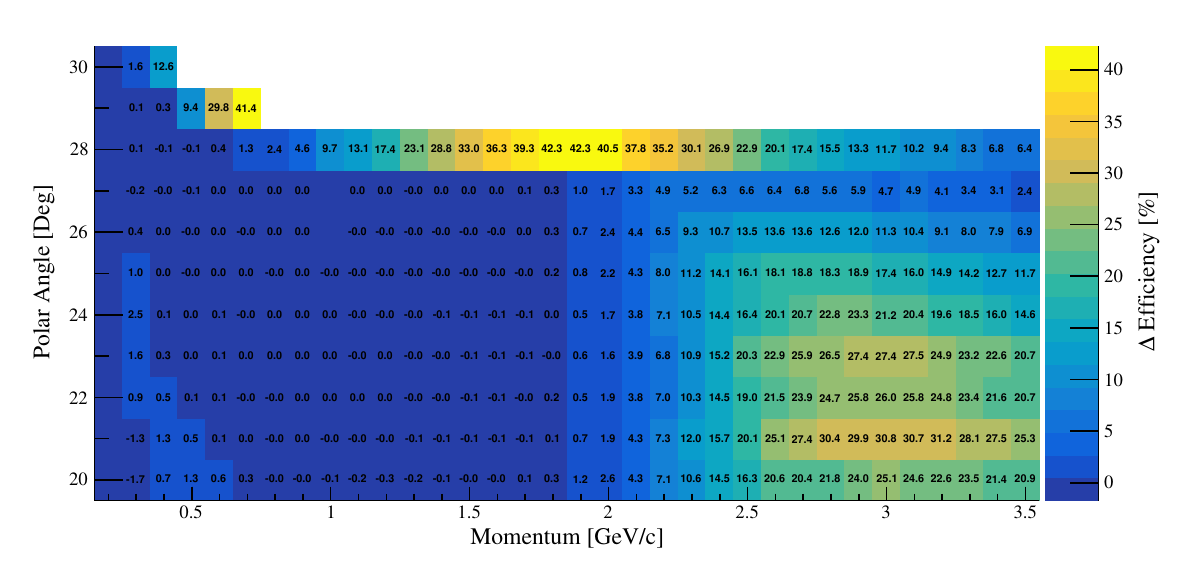}
	\caption{Difference in pion identification efficiency
		(imaging-based minus TOF-based) at different generated momenta $p$
		and generated polar angles $\theta$, at a fixed kaon misidentification rate of 2\%. The differences are expressed in percentage points}
	\label{fig:imaging_tof_eff_difference}
\end{figure*}

\begin{figure*}[htbp]
	\centering
	\includegraphics[height=7cm, keepaspectratio]{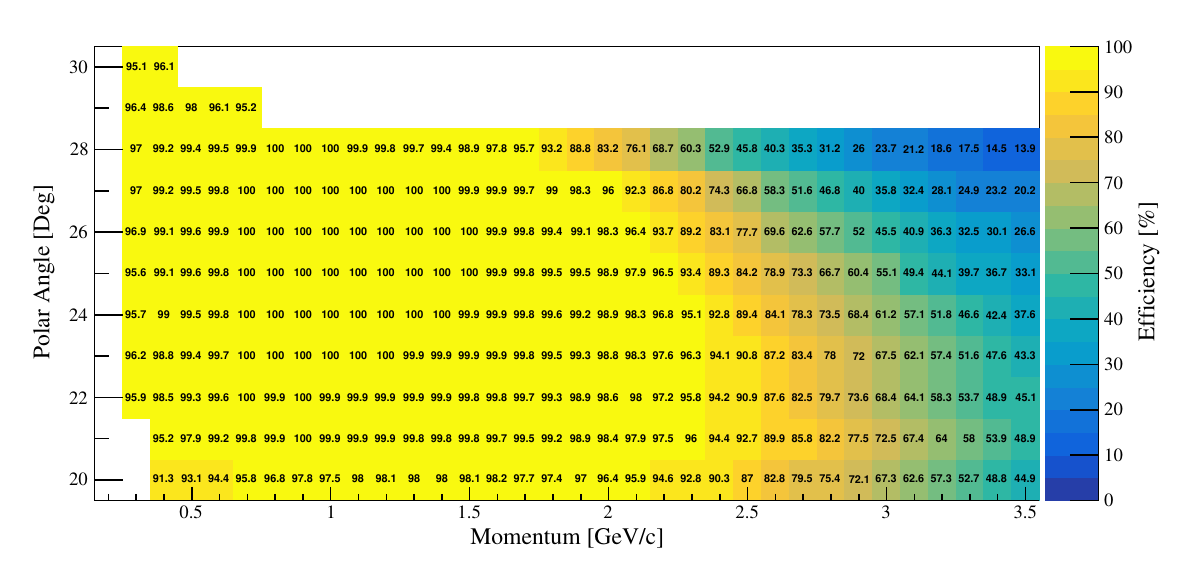}
	\caption{Single-track pion identification efficiency obtained with
		the hybrid reconstruction strategy at different generated momenta $p$
		and generated polar angles $\theta$, at a fixed kaon misidentification rate of 2\%}
	\label{fig:single_perf}
\end{figure*}

Figures~\ref{fig:timging_imaging_comparison} and~\ref{fig:imaging_tof_eff_difference}
show the pion identification efficiencies obtained with the two algorithms
and their difference at a fixed kaon misidentification rate of 2\%.
The imaging-based algorithm generally provides better PID performance,
particularly at high momenta and near the detector edges, whereas the
TOF-based algorithm achieves comparable performance over much of the
kinematic region with $p\leq1.8$\,GeV/$c$.

This performance improvement comes at the expense of increased
computational cost. For single-track samples at 2\,GeV/$c$, the
TOF-based and imaging-based algorithms require approximately 100 and
500\,ms of CPU time per event, respectively. A hybrid reconstruction
strategy is therefore developed to exploit the computational efficiency
of the TOF-based algorithm while retaining the imaging-based algorithm
in regions where it provides a significant improvement in PID performance.

Based on the observed performance differences, the algorithm selection
is determined by the track momentum $p$ and the polar angle
$\theta_{\rm hit}$ of the track impact point on the radiator:
\begin{itemize}
	\item The imaging-based algorithm is used if
	$\theta_{\rm hit}>27^\circ$ or $p>1.8$\,GeV/$c$.
	\item The TOF-based algorithm is used otherwise.
\end{itemize}

\begin{figure}[htbp]
    \centering
    \includegraphics[width=\linewidth]{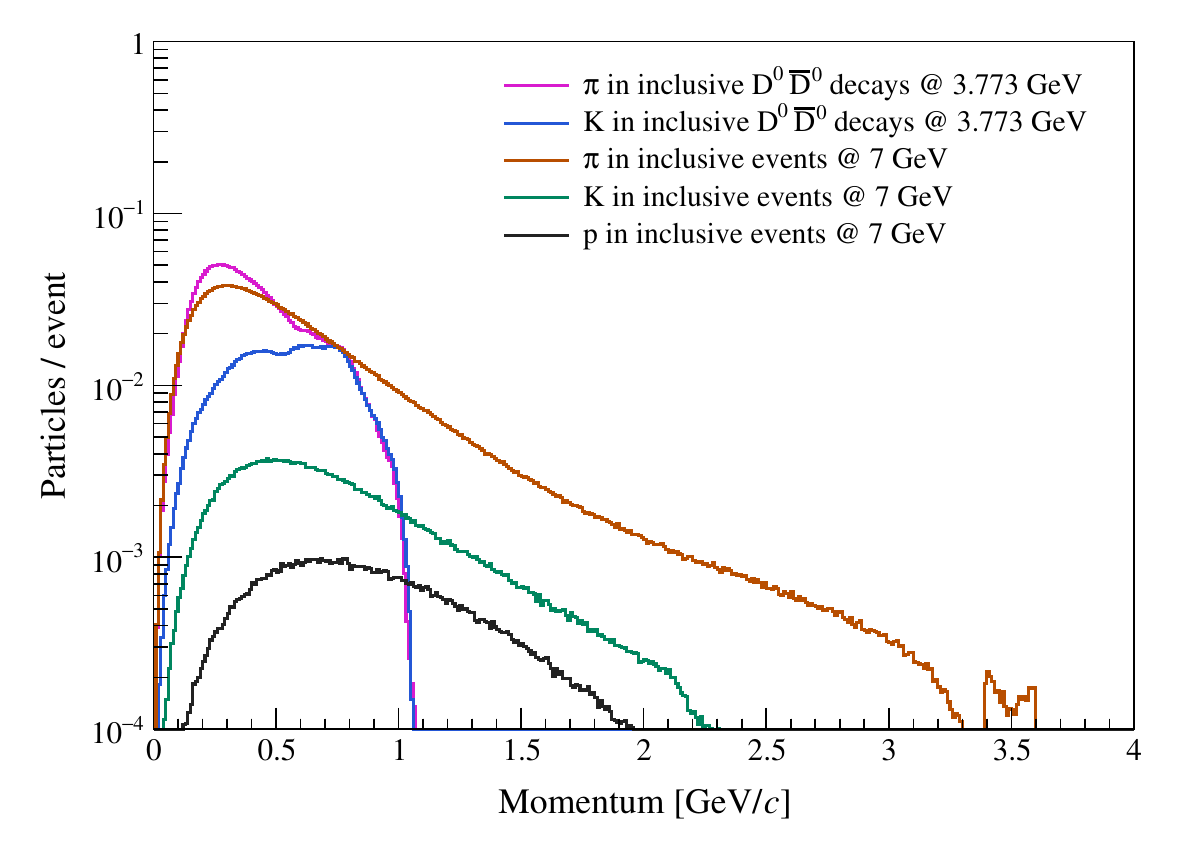}
    \caption{Momentum distributions per event for pions and kaons in inclusive
    $D^0\bar{D}^0$ decays at $\sqrt{s}=3.773$\,GeV and for pions, kaons,
    and protons in inclusive events at $\sqrt{s}=7$\,GeV}
    \label{fig:physics_momentum}
\end{figure}

\figurename~\ref{fig:single_perf} shows the PID performance of the hybrid
reconstruction strategy at a fixed kaon misidentification rate of 2\%.
Compared with the uniformly generated single-track samples, the simulated
physics events described in Section~\ref{subsec:physics_performance}
contain a larger fraction of low-momentum tracks, with most pions and
kaons having momenta below 2\,GeV/$c$, as shown in
\figurename~\ref{fig:physics_momentum}.
This momentum distribution favors more frequent use of the
computationally efficient TOF-based algorithm. For the two simulated
physics samples, the hybrid strategy reduces the mean DTOF reconstruction
CPU time from approximately 160 to 70\,ms per event, corresponding to
a reduction of approximately 56\% relative to the imaging-based
configuration.

At $p\leq400$\,MeV/$c$, only a small fraction of pions and kaons traverse the MDC endplate and satisfy the track-selection criteria. The surviving particles undergo substantial energy loss in the upstream material, resulting in fewer detected Cherenkov photons and consequently lower PID efficiency for the selected tracks. At $\theta=28^\circ$, tracks intersect the radiator near its boundary, where the reduced photon yield leads to a pronounced degradation in PID efficiency. The limited spatial expansion of the Cherenkov rings in this region also reduces the differences between the photon-hit patterns of pions and kaons, further degrading the PID performance. At high momenta, the decreasing difference in particle velocity $\beta$ between pions and kaons reduces the discrimination power. Nevertheless, at 2\,GeV/$c$, the pion identification efficiency exceeds 97\% at a kaon misidentification rate of 2\% over much of the detector acceptance.

Under an equal-width Gaussian approximation, this working point corresponds to a separation power of approximately $4\sigma$. This is qualitatively consistent with the $4.40\sigma$ $\pi/p$ separation measured in the prototype beam test at 4\,GeV/$c$ and normal incidence, for which the time-of-flight difference per unit flight path is close to that for $\pi/K$ at 2\,GeV/$c$~\cite{lin2026dtofbeam}.

\subsection{Multi-Track Strategy Comparison}
To evaluate the performance of the Batch and Split modes when nearby tracks interfere in the same DTOF sector,
dedicated MC samples of $\pi\pi$,
$\pi K$, and $KK$ pairs are generated. Both tracks have a momentum of 2.0\,GeV/$c$. Their directions are randomly
generated within the DTOF acceptance, while the opening angle $\alpha$, defined as the angle between
the two track directions, is fixed for each sample. The comparison covers $1^\circ\leq\alpha\leq30^\circ$. The same
DTOF background mixing used in the single-track study is included in all three multi-track samples. Events are
retained only if neither primary particle decays, both hit the DTOF radiator, and each is associated with one of
exactly two reconstructed charged tracks that can be extrapolated to the DTOF radiator.

\begin{figure*}[htbp]
    \centering
    \begin{subfigure}[t]{0.48\textwidth}
        \centering
        \includegraphics[width=\linewidth]{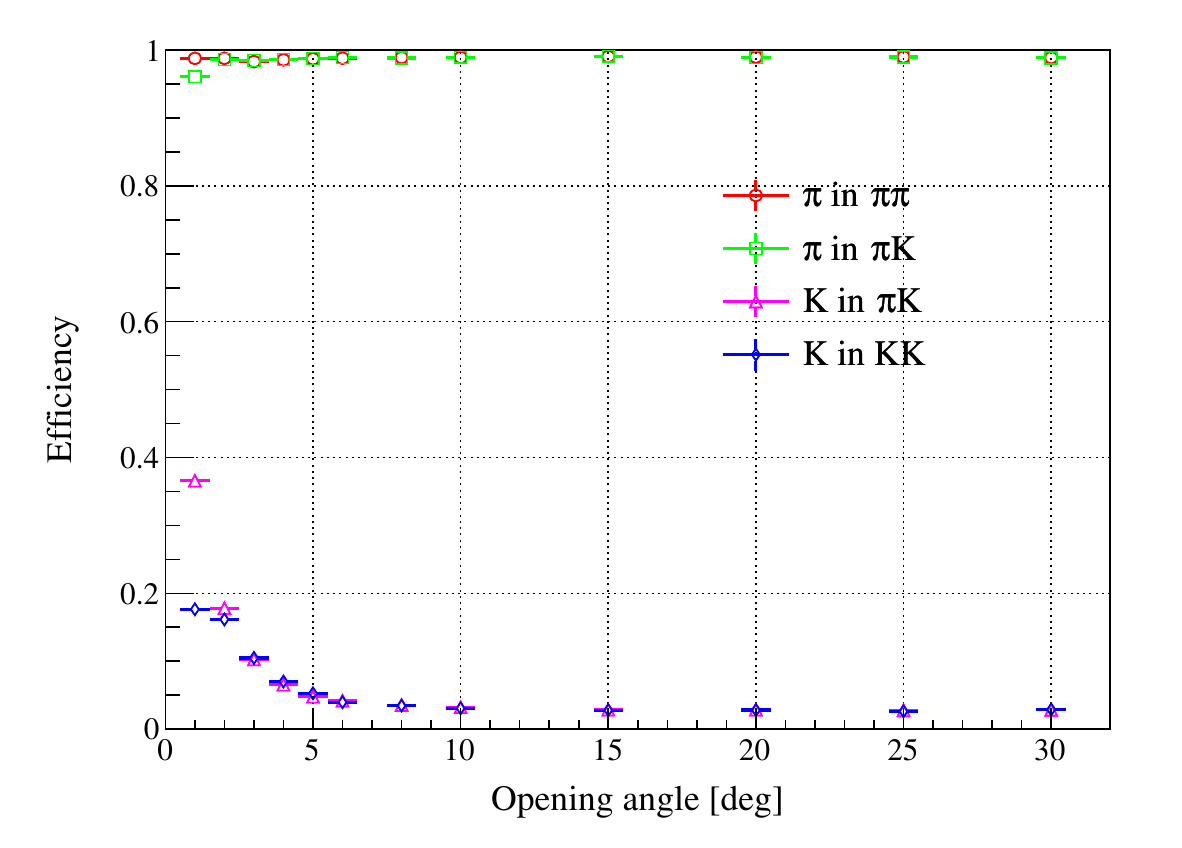}
        \caption{Split mode}
        \label{fig:split_mode}
    \end{subfigure}
    \hfill
    \begin{subfigure}[t]{0.48\textwidth}
        \centering
        \includegraphics[width=\linewidth]{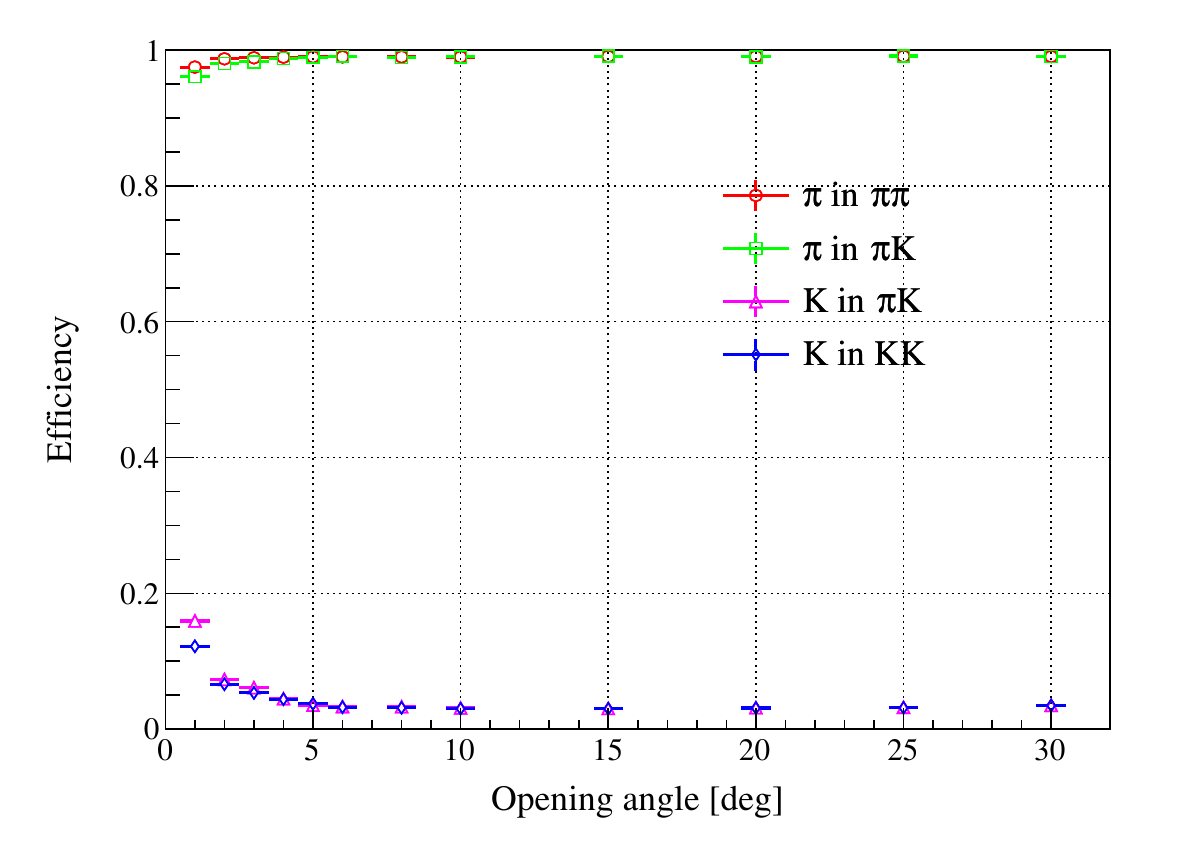}
        \caption{Batch mode}
        \label{fig:batch_mode}
    \end{subfigure}
    \caption{Pion identification efficiencies and kaon misidentification rates
    in the multi-track samples at different opening angles $\alpha$,
    obtained with the imaging-based algorithm in (a) Split and (b) Batch modes.
    Both tracks have a generated momentum of 2.0\,GeV/$c$. The common criterion $\Delta\log\mathcal{L}_{\pi K}>0$
    is applied to identify pion tracks}
    \label{fig:multi_track_perf}
\end{figure*}

The multi-track samples are reconstructed separately using the Split and Batch modes described in
Section~\ref{sec:reconstruction}, with the imaging-based algorithm used in both modes.
\figurename~\ref{fig:multi_track_perf} compares the resulting $\pi$
identification efficiencies and $K$ misidentification rates as functions of the opening angle $\alpha$. 
The common criterion $\Delta\log\mathcal{L}_{\pi K}>0$ is applied to identify pion tracks.
For $5^\circ<\alpha\leq30^\circ$, both modes achieve a pion identification efficiency
above 98\% for pion tracks in the $\pi\pi$ and $\pi K$ samples, while the kaon
misidentification rate remains below 5\% for kaon tracks in the $\pi K$ and $KK$ samples.
The higher kaon misidentification rate relative to the single-track result arises
from the asymmetry of the pion and kaon $\Delta\log\mathcal{L}_{\pi K}$ distributions
about zero. The common criterion favors the pion hypothesis, retaining a high pion
efficiency at the cost of a higher kaon misidentification rate. 
The overall PID performance remains comparable to that in the single-track study.

When $\alpha$ decreases below $5^\circ$, the $\pi/K$ discrimination degrades as the interference between the
two tracks becomes stronger. Their trajectories in the MDC can nearly overlap, compromising the track fit or
even causing the tracks to be merged. Even when both tracks are reconstructed, overlapping MDC hits degrade 
the precision of momentum and position estimation supplied to the DTOF reconstruction, while the overlap of their DTOF
photon hit maps increases the ambiguity in associating detected photons with individual tracks. These effects
together reduce the PID performance.

At small opening angles, Split mode retains a high pion identification efficiency,
while the kaon misidentification rate increases substantially, as shown in
\figurename~\ref{fig:split_mode}.

Batch mode gives slightly better performance for opening angles below $5^\circ$,
consistent with its joint treatment of competing photon contributions from nearby tracks.
At larger opening angles, the two modes provide comparable performance.
Split mode is selected as the baseline strategy because it provides independent
per-track likelihood values that can be directly combined with information from other
subdetectors in the Global PID algorithm.

\begin{figure*}[htbp]
    \centering
    \begin{subfigure}[t]{0.48\textwidth}
        \centering
        \includegraphics[width=\linewidth]{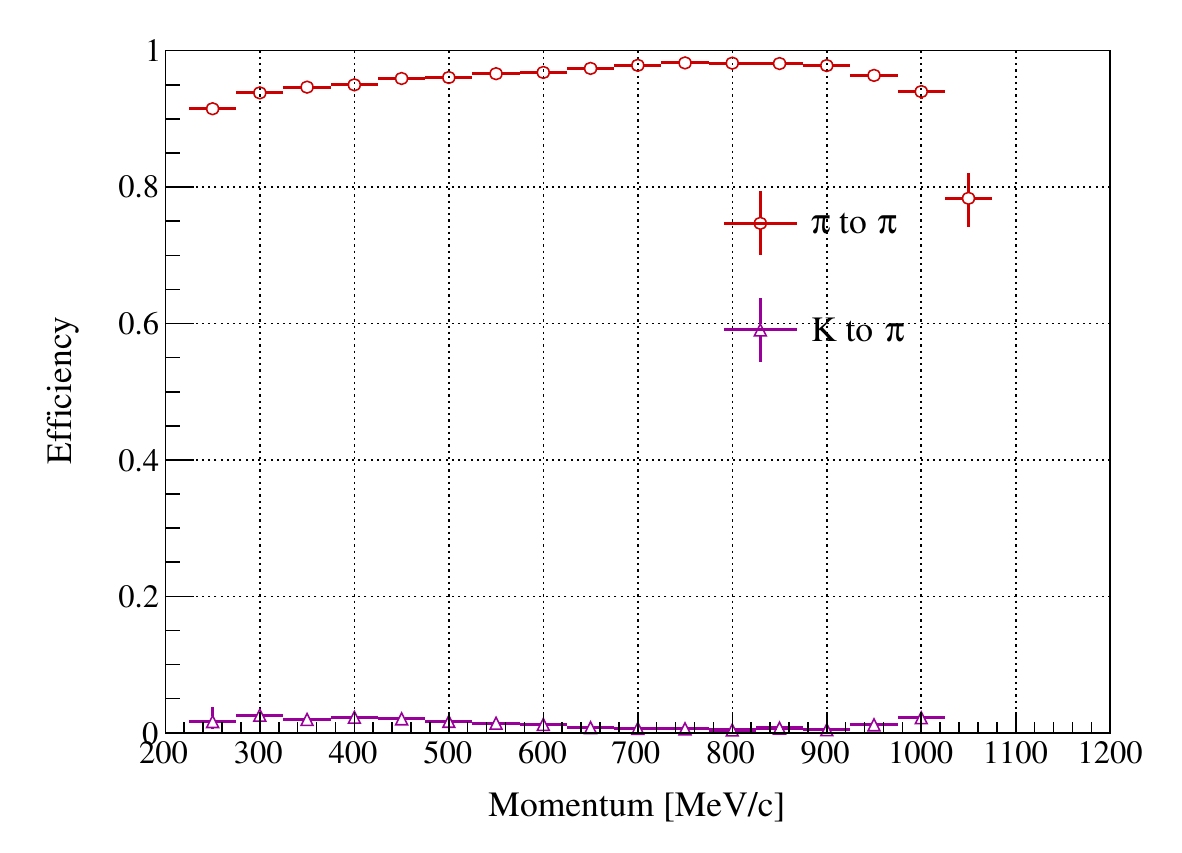}
        \caption{Dependence on momentum}
        \label{fig:D0_mom}
    \end{subfigure}
    \hfill
    \begin{subfigure}[t]{0.48\textwidth}
        \centering
        \includegraphics[width=\linewidth]{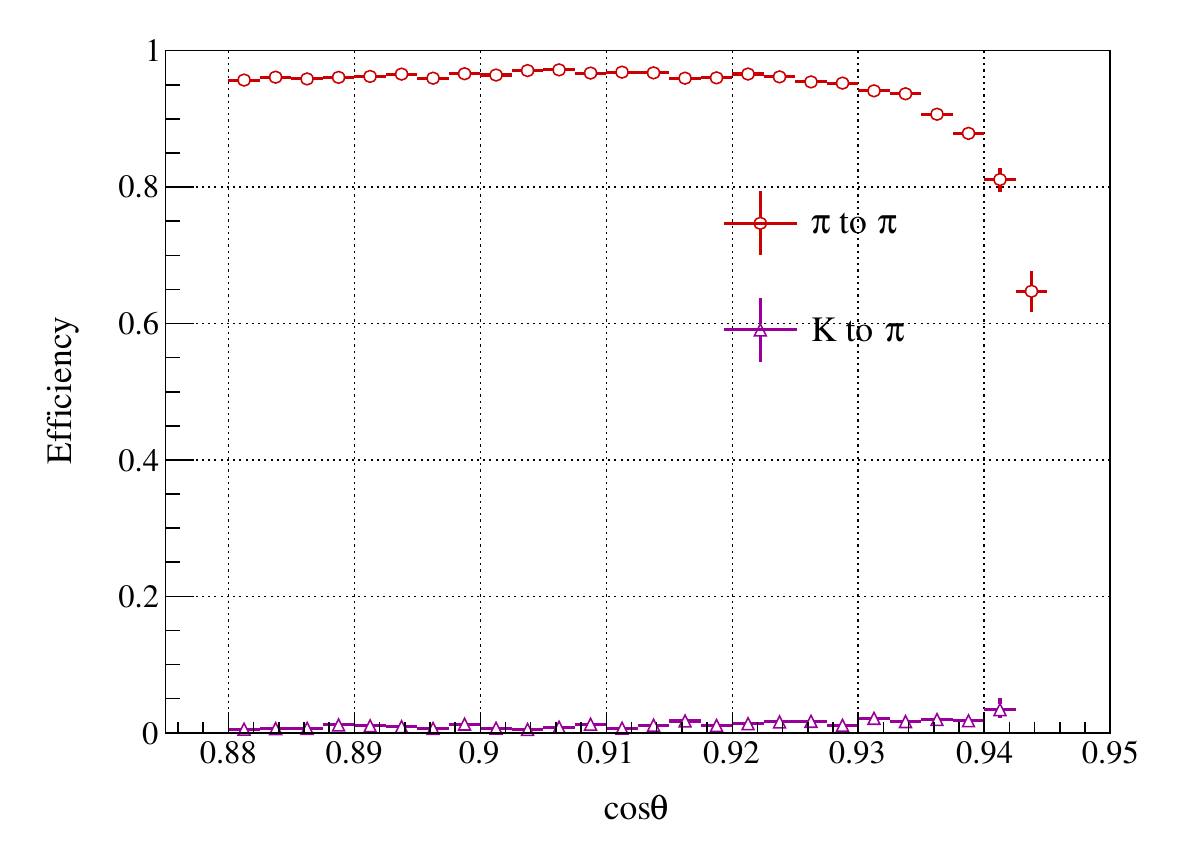}
        \caption{Dependence on $\cos\theta$}
        \label{fig:D0_theta}
    \end{subfigure}
\caption{Pion identification efficiency and kaon misidentification rate in inclusive $D^0$ and $\bar{D}^0$ decays at
$\sqrt{s}=3.773$\,GeV. The common criterion $\Delta\log\mathcal{L}_{\pi K}>0$
is applied to identify pion tracks}
    \label{fig:D0_decay}
\end{figure*}

\section{Evaluation with Physics Events}
\label{subsec:physics_performance}

Two complementary physics samples are generated using KKMC~\cite{jadach2000kkmc}:
inclusive $D^0$ and $\bar{D}^0$ decays probe the low-to-intermediate momentum region,
whereas inclusive $e^+e^-$ collision events at $\sqrt{s}=7$\,GeV extend the validation
to high-momentum tracks. For the $D^0\bar D^0$ sample, the particle decays are simulated
using EvtGen~\cite{lange2001evtgen}. These samples
represent two important components of the STCF physics program: precision charm studies near the open-charm
threshold and hadron spectroscopy and QCD studies at higher energies. Reliable $\pi/K$ separation is essential
for reconstructing charm decays and identifying complex hadronic final states in both cases.

These samples are used to evaluate the full simulation and reconstruction workflow in realistic event topologies. In contrast to the controlled samples, for which background is mixed only in
the DTOF, the physics samples include background mixing for the full detector. Both samples are reconstructed using the hybrid strategy with Split mode.

Pions and kaons are selected from the final states of these inclusive samples for the PID evaluation.
They are retained only if the MC particle hits the DTOF radiator and is associated with
a reconstructed track that can be extrapolated to the DTOF radiator. As in the multi-track study, the common criterion
$\Delta\log\mathcal{L}_{\pi K}>0$ is applied to identify pion tracks.
The momentum $p$ and polar angle $\theta$ used in these distributions are obtained from the reconstructed track
momentum at the point of closest approach. 

\subsection{Inclusive $D^0\bar D^0$ Decays}
To validate the PID performance in the low-to-intermediate momentum region, inclusive $D^0\bar D^0$ decay
samples are generated at $\sqrt{s}=3.773$\,GeV. This energy corresponds to the $\psi(3770)$ resonance,
where $D^0\bar D^0$ pairs are copiously produced, yielding relatively low-momentum particles in their decays.

\figurename~\ref{fig:D0_decay} shows the PID performance for this sample. The error bars represent
68.3\% Clopper--Pearson binomial confidence intervals, and bins containing fewer than 100 selected tracks are
omitted because of their large statistical uncertainties. The final-state $\pi/K$ momenta are
predominantly below 1\,GeV/$c$. The efficiency loss at very low momentum follows the same energy-loss and
reduced-photon-yield mechanism observed in the single-track study.
For momentum bins centered between 0.45 and 0.95\,GeV/$c$, the pion identification efficiency is approximately
96--98\%, while the kaon misidentification rate remains below 3\%.

\subsection{Inclusive Events at \texorpdfstring{$\sqrt{s}=7$\,GeV}{sqrt(s) = 7 GeV}}
To evaluate PID performance in the high-momentum region, inclusive $e^+e^-$ collision samples are generated at
$\sqrt{s}=7$\,GeV. These samples contain a significant fraction of final-state
$\pi$ and $K$ mesons with momenta above 2\,GeV/$c$, providing a stringent test for the DTOF system.

\begin{figure*}[htbp]
    \centering
    \begin{subfigure}[t]{0.48\textwidth}
        \centering
        \includegraphics[width=\linewidth]{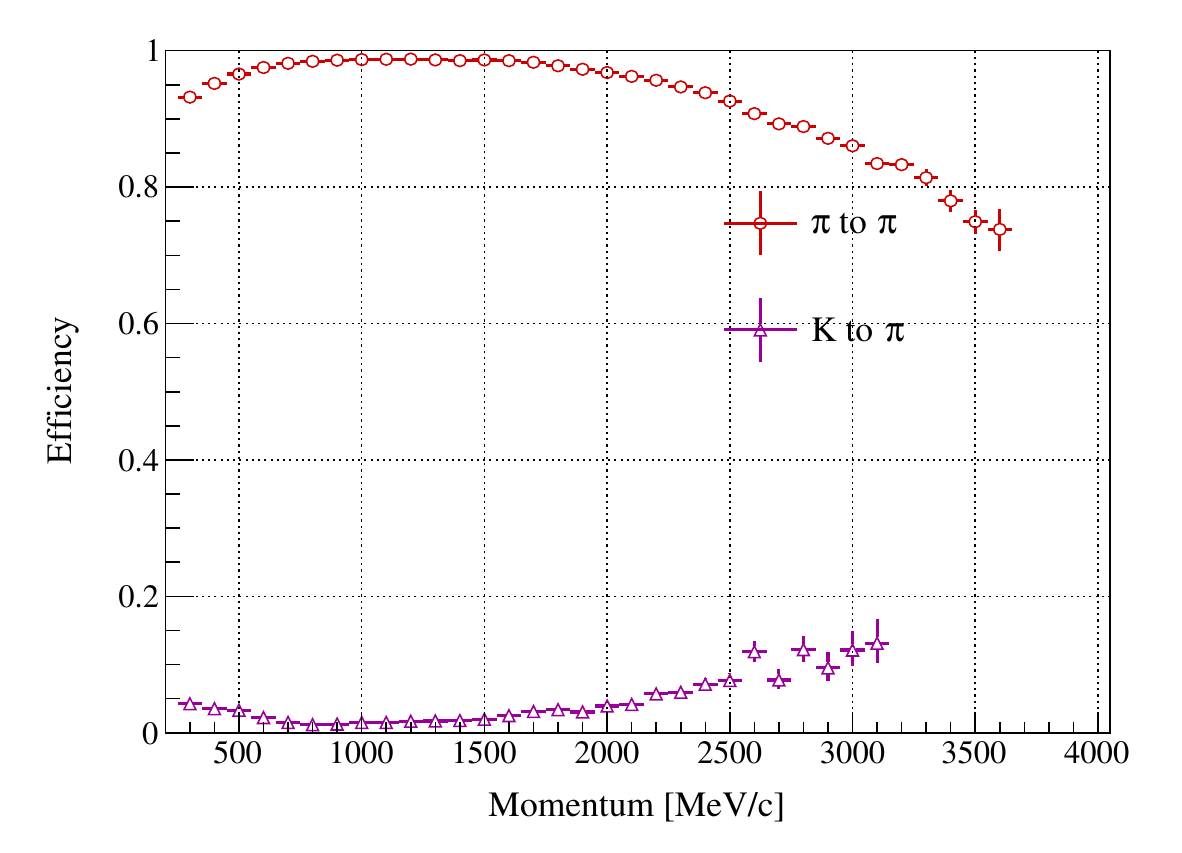}
        \caption{Dependence on momentum}
        \label{fig:inclusive_mom}
    \end{subfigure}
    \hfill
    \begin{subfigure}[t]{0.48\textwidth}
        \centering
        \includegraphics[width=\linewidth]{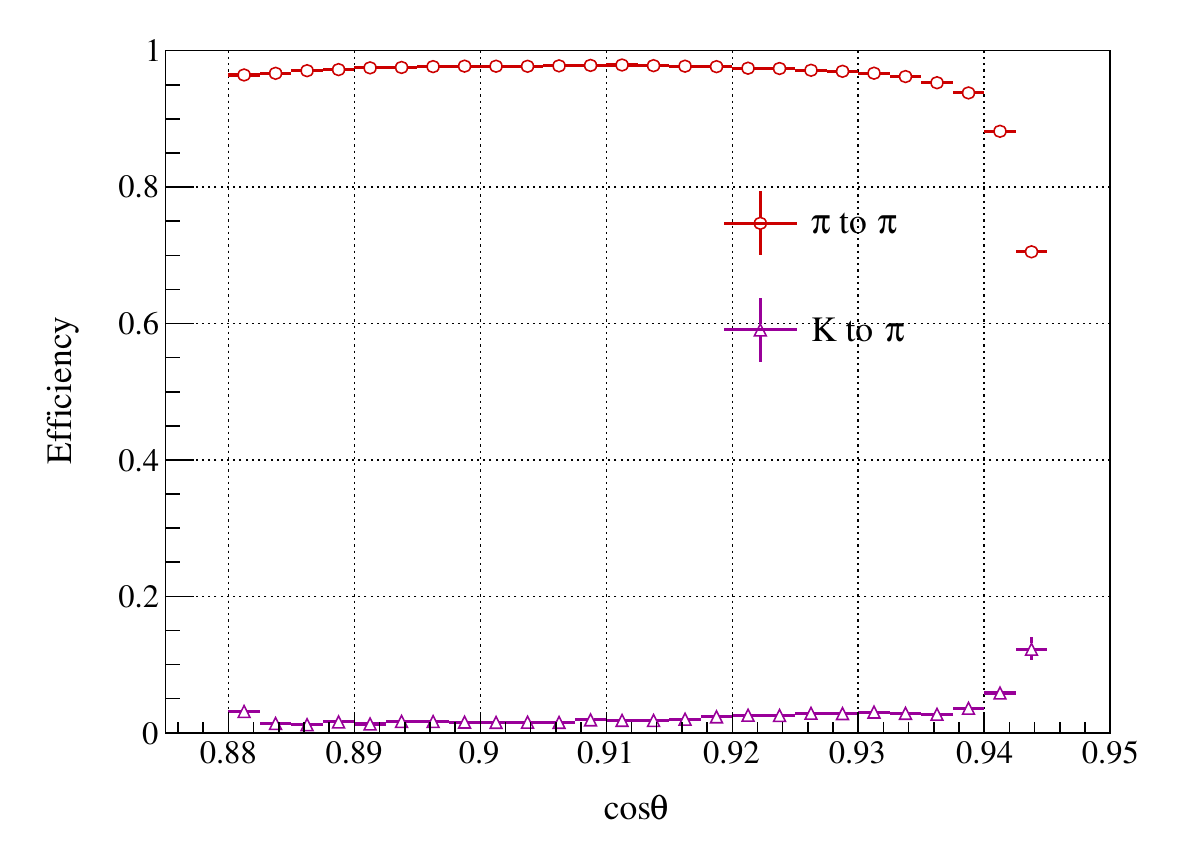}
        \caption{Dependence on $\cos\theta$}
        \label{fig:inclusive_theta}
    \end{subfigure}
\caption{Pion identification efficiency and kaon misidentification rate in inclusive $e^+e^-$ collision events at
$\sqrt{s}=7$\,GeV. The common criterion $\Delta\log\mathcal{L}_{\pi K}>0$
is applied to identify pion tracks}
    \label{fig:inclusive_7GeV}
\end{figure*}

\figurename~\ref{fig:inclusive_7GeV} shows the $\pi$ identification efficiency and the corresponding $K$
misidentification rate at different momenta $p$ and $\cos\theta$. The same statistical treatment and
minimum-entry requirement as in the $D^0\bar D^0$ study are applied. A similar efficiency loss is observed at
very low momentum. For momentum bins centered between 0.4 and 2.0\,GeV/$c$, the pion identification efficiency is
approximately 95--99\%, with a kaon misidentification rate below 4\%.
At higher momentum, the decreasing velocity $\beta$ difference between pions and kaons
leads to a gradual loss of discrimination power, as discussed in the single-track study.
The kaon sample becomes smaller at high momentum, leading to larger statistical uncertainties in the
misidentification rates for $p>2.6$\,GeV/$c$ in \figurename~\ref{fig:inclusive_mom}.

Taken together, the two samples validate the reconstruction in both the low-to-intermediate and high-momentum
regions. The DTOF reconstruction retains useful $\pi/K$ discrimination in physics events simulated within the full STCF detector model.

\section{Conclusion}
\label{sec:conclusion}
This study extends the previous standalone DTOF investigations by simulating the DTOF within the full STCF detector model and integrating its simulation, digitization, and reconstruction into the OSCAR offline software framework. The DTOF endcaps are moved inward to avoid overlap with other subdetectors in the full STCF detector model.
The simulated photon hits are digitized using MCP-PMT response models based on laser-test data, with channel dead time and background mixing also included.
The digitized photon hits and charged-particle tracks extrapolated to the DTOF radiator are used as inputs to reconstruction.

The TOF-based and imaging-based algorithms use a revised extended likelihood that incorporates the expected signal yield without explicit signal--background convolution.
The hybrid strategy switches between the two algorithms according to track momentum and radiator impact position to reduce the mean DTOF reconstruction CPU time.
In the two simulated physics samples, the hybrid strategy reduces
the mean DTOF reconstruction CPU time by approximately 56\%
relative to the imaging-based configuration.
At 2\,GeV/$c$, it maintains a pion identification efficiency above 97\% over much of the detector acceptance at a kaon misidentification rate of 2\%.
The single-track separation is comparable to that observed in the prototype beam test at a kinematically comparable working point~\cite{lin2026dtofbeam}.

Two processing modes, Batch and Split, are developed to handle overlapping photon signals when multiple tracks hit the same DTOF sector.
Using the common criterion $\Delta\log\mathcal{L}_{\pi K}>0$, both modes achieve a pion identification efficiency above 98\%
and a kaon misidentification rate below 5\% for $5^\circ<\alpha\leq30^\circ$.
Batch mode performs slightly better at smaller opening angles, but Split mode is selected as the baseline because
it supplies independent likelihood values for Global PID. 

The inclusive $D^0\bar D^0$ decays and inclusive 7-GeV $e^+e^-$ collision events are reconstructed with the hybrid
reconstruction strategy and Split processing. These results demonstrate that the integrated DTOF workflow retains pion--kaon discrimination in physics events with full-detector background mixing, providing a basis for future STCF studies requiring endcap PID.

Future work will refine the detector modeling, including the readout electronics and mechanical design,
to evaluate the detector performance under more realistic experimental conditions.

\backmatter

\section*{Statements and Declarations}

\bmhead{Funding}
This work is supported by the National Key Research and Development Program of China under Contracts
No. 2022YFA1602200 and No. 2023YFA1607200;
the National Natural Science Foundation of China (NSFC) under Contracts
No. 12341501, No. 12341503, No. 12341504, and No. 12475091;
the international partnership program of the Chinese Academy of Sciences
Grant No. 211134KYSB20200057;
Guangzhou Navigation Project No. 2024A04J6334.

\bmhead{Author contributions}
Zhenzhuo Liang: Software, Validation, Visualization, Formal analysis, Writing -- original draft.
Yutong Feng: Software, Validation, Visualization, Formal analysis, Writing -- original draft.
Wenhui Tian: Software, Validation.
Binbin Qi: Conceptualization, Methodology, Software, Formal analysis, Writing -- original draft, Writing -- review \& editing.
Xuesen Lin: Software, Validation.
Hao Pang: Software, Validation.
Cong Geng: Supervision, Writing -- review \& editing.
Ming Shao: Conceptualization, Methodology, Investigation, Resources, Supervision, Project administration, Funding acquisition, Writing -- review \& editing.
Jianbei Liu: Resources, Supervision, Project administration, Funding acquisition, Writing -- review \& editing.

\bmhead{Competing interests}
The authors declare that they have no known competing financial interests or personal relationships that could
have appeared to influence the work reported in this paper.

\bmhead{Data Availability Statement}
The simulation data supporting the findings of this study are available from the corresponding author on reasonable request.

\bmhead{Code Availability Statement}
The code developed for this study is available from the corresponding author on reasonable request.

\end{document}